\documentclass[DIV=11, 11pt]{scrartcl}
\usepackage[utf8]{inputenc}
\usepackage[T1]{fontenc}
\RequirePackage[style=authoryear, isbn=false, maxcitenames=2]{biblatex}
\AtEveryBibitem{\clearfield{month}}
\AtEveryBibitem{\clearfield{day}}

\usepackage[english]{babel}
\usepackage{csquotes}
\MakeAutoQuote{“}{”}
\usepackage{eurosym}
\usepackage{booktabs}
\usepackage{tabularx}
\usepackage{graphicx}
\usepackage{subcaption}
\usepackage[osf]{garamondlibre}
\usepackage[otfmath]{newtx}
\usepackage{microtype}
\usepackage{hyperref}
\begin{document}

\title{From Trust to Understanding}
\subtitle{How AI Literacy Mediates Explainable AI effectiveness -- Experimental Evidence from HR Professionals\footnote{The study's data is openly available at DOI: \url{https://doi.org/10.5281/zenodo.17708792} \parencite{Simbeck.2025}.}}

\date{}

\author{Yannick Kalff (HTW Berlin) \& Katharina Simbeck (HTW Berlin)}

\publishers{Corresponding author: Katharina Simbeck, HTW Berlin University of Applied Sciences, Treskowallee 8, D-10318 Berlin, Germany. \href[]{mailto:simbeck@htw-berlin.de}{simbeck@htw-berlin.de}.}

\maketitle

\begin{abstract}
Explainable AI (XAI) is promoted as a remedy for opaque algorithmic decisions, yet its efficacy for non-technical Human Resource (HR) managers remains uncertain. This study investigates the impact of AI literacy on the effectiveness of XAI in Human Resource Management (HRM) decision making. We present evidence from a randomized controlled experiment with 410 German HR managers who assessed dashboards of AI-based Human Resource Management tools with three different Explainable AI elements: feature importance, counterfactual explanations (what‑if), and model criteria. We investigated whether AI literacy influences both subjective perception and objective understanding of interfaces. Mediation analysis reveals that AI literacy reliably enhances subjective perception, which in turn mediates 40--70\,\% of the gains in objective understanding; direct effects are inconsistent. Feature importance consistently enhances comprehension, counterfactual explanations yield mixed results, and model criteria can impair understanding among low‑literacy users. High‑literacy users begin with lower baseline accuracy yet achieve larger learning gains, suggesting overconfidence and limits of generic dashboard explanations. Our findings indicate that responsible Human-AI interactions in HRM require pairing XAI with AI literacy-building and layered, audience‑adaptive dashboard explanations to calibrate trust, support sound decisions, and meet transparency expectations under emerging regulations.
\end{abstract}

\newpage
\section{Introduction}
The ongoing diffusion of Artificial Intelligence (AI) technologies is increasingly transforming how Human Resource Management (HRM) is taking decisions. New HR tools with embedded AI functionalities support HR decision needs across the entire employee life cycle -- from recruitment, talent development, and retention to offboarding -- enabling efficient and rapid decision-making, leveraging automation, and augmenting HR managers’ capacities \parencite{Arora.2021, Bohmer.2023, Bondarouk.2016, Fenwick.2024}. At the same time, the introduction of AI technologies has also sparked intense discussions about the responsible application of AI, as well as the responsibilities of HR and organizations in utilizing these technologies. Several literature reviews have examined future opportunities, yet they have also emphasized the risks associated with AI in HRM \parencite{Budhwar.2022, Charlwood.2022, Chowdhury.2023a, Zhai.2024}. Recent results further indicate, that AI technologies applied in HR are less accepted by managers than in other departments of companies \parencite{Gieselmann.2025}.

Significant ethical considerations arise in areas such as automated decision-making, fairness, discriminatory AI models, biased training data, and transparency in AI interactions and decisions \parencite{Fabris.2024, Kochling.2024, Simbeck.2019, Kochling.2021}. Beyond ethics, a crucial issue remains: the correct functioning of AI. Any AI-supported decision made by HR managers must not only be ethically and legally sound but also economically and strategically viable for the organization. Amid these transformations, HR managers remain at the center as executors of decisions or correctors of biased and misaligned models, while being tasked with understanding what is happening within opaque black box models \parencite{Deepa.2024, Loscher.2022, Diefenhardt.2024, Kalff.2025a}.  

HR managers are responsible for adapting their practices, using, understanding, and assessing AI-driven tools, correcting AI-based recommendations, and justifying compliance with or rejection of AI-generated decisions. They must build trust in AI, and in their capabilities. While HR managers are expected to use AI tools competently, they are rarely technical AI experts or data scientists \parencite{Loscher.2022}. Nonetheless, they are accountable for making sound decisions and mitigating the risks and biases introduced by AI tools \parencite{Lippert.2024}. HR managers need proficient non-technical “AI literacy” \parencite{Laupichler.2023, Laupichler.2023b} to effectively evaluate and comprehend AI tools, their foundations, and their outputs. Successful Human-AI interactions in HR require the development of suitable technical understanding, critical assessment capabilities and practical competencies to leverage AI-supported HR software. For such software HR managers require user interfaces that provide insights into data origins, AI processes, and the risks and uncertainties to contextualize and adjust their decisions \parencite{Bader.2019}.  

Human-AI interactions does benefit form explainable AI (XAI), a growing field that focuses on providing transparency and interpretability in AI systems, models, and results \parencite{Beisbart.2022, Gunning.2019, Molnar.2022}. XAI techniques offer explanations in various forms to illustrate, either globally, how an AI model works, or locally, how a specific result was produced \parencite{Bodria.2023, Speith.2022}. Such explanations help technical professionals trace errors, fix bugs, and resolve issues. Specifically designed for non-technical users, these explanations can also support HR managers in understanding AI outputs, recognizing system or model limitations, and safeguarding decision-making. Nevertheless, simply adding explanations to a recruitment dashboard does not guarantee meaningful results \parencite{Kalff.2025c}. For XAI solutions to be effective, HR managers must be capable of interpreting and critically assessing the provided information \parencite{Bauer.2023}.

We argue that AI literacy -- encompassing knowledge, skills, and attitudes toward AI \parencite{Laupichler.2023, Carolus.2023} -- is critical to both the perceived and actual effectiveness of XAI in HR applications. Subjectively, it shapes perceptions of the usefulness and trustworthiness of explanations, while objectively, it determines how accurately professionals interpret AI-generated results. Despite prior emphasis on contextualized explanations \parencite{Chromik.2021a}, the influence of user AI literacy on XAI effectiveness remains understudied. Explanations are only valuable if users comprehend them. For instance, understanding feature importance requires knowledge of model development, whereas interpreting case-specific rankings demands insight into feature-outcome relationships. Insufficient AI literacy may lead HR managers to overlook key XAI aspects, dismiss contradictory explanations, or fail to recognize AI interactions, thereby impairing critical evaluation. Even well-designed explanations may then foster misplaced trust or reinforce misconceptions.

This study addresses this gap by examining how non-technical HR professionals subjectively perceive XAI (e.g., usefulness, trustworthiness), how XAI supports accurate output interpretation, and how AI literacy relates to explanatory effectiveness. Clarifying this relationship is essential for responsible AI assisted decision-making in HR, ensuring the unbiased application of tools and the design of well-informed XAI. Without understanding user comprehension, organizations risk implementing XAI that promotes unwarranted trust or skepticism. As regulatory transparency demands grow \parencite{Kuhl.2023a}, compliance hinges on decision-makers’ ability to grasp explanations. Organizations must therefore ensure that HR AI systems incorporate explainability while equipping professionals with the literacy to use them responsibly. 

We pose the following research questions:
\begin{description}
\item[RQ1] How does an HR manager’s AI literacy influence their subjective perceptions and objective understanding of HR software interfaces, and how are these perceptions and understanding affected by XAI elements? 

\item[RQ2] How does an HR manager’s subjective perception mediate the relationship between their AI literacy and their objective understanding of HR software interfaces? 
\end{description}

This study examines the role of AI literacy as a foundation for explainable AI (XAI) in HR contexts. We first identify a key research gap (Section~\ref{sec:researchgap}), then present an experimental study involving 410 German HR managers at varying career stages (Section~\ref{sec:researchdesign}). Participants evaluated HR software interfaces—initially without explanations, then with XAI-enhanced metrics, results, and decision rationales. Assessments covered both subjective perceptions (e.g., perceived helpfulness, informativeness, and trustworthiness of dashboards) and objective understanding (accuracy in interpreting dashboard content). Our findings (Section~\ref{sec:results}) reveal that while AI literacy improves subjective perceptions, its impact on objective understanding is inconsistent. Subjective perceptions also mediate the relationship between AI literacy and the effectiveness of XAI elements. We discuss these results (Section~\ref{sec:discussion}) and conclude with implications for Human-AI interactions in the HR field (Section~\ref{sec:conclusion}).

\section{Theoretical background and current research}
\label{sec:researchgap}
\subsection{XAI}
XAI has emerged as a significant interdisciplinary field with various scholarly perspectives and diverse, sometimes even contested, definitions and understandings. Across recent literature, XAI is principally portrayed from three predominant perspectives: technical-computational, socio-psychological, and ethical-governance.

First, pragmatic definitions frame XAI as \enquote{any technique that helps the user or developer of ML models understand why models behave the way they do} \parencite[1]{Bhatt.2020}. The technical-computational domain emerged from early DARPA programs that worried about the opacity of deep learning models \parencite{Gunning.2019}. Models can be \enquote{explainable by design} -- e.g., decision trees -- or require a separate explanatory layer \parencite[1721]{Bodria.2023}. Engineers primarily evaluate explainability by measuring fidelity -- how closely a surrogate explanation mimics the original model -- while also considering computational efficiency and scalability \parencite{BarredoArrieta.2020}. Scholars emphasize the techniques and methodologies used to illustrate decision-making processes within opaque algorithmic systems (i.e., black boxes \parencite{Adadi.2018}). A substantial focus lies on the interpretability and transparency of machine learning models, especially deep-learning networks, seeking ways to reveal internal processes at varying levels of granularity. Therefore, Guidotti et al. \parencite{Guidotti.2019} distinguish, for example, the global explanation of a system's functionality from local explanations of single events or decisions. Visualization methods or approximation models, such as LIME and SHAP, have become prominent tools for providing human-understandable explanations of algorithmic outcomes \parencite{Molnar.2022, Gunning.2019}. Nevertheless, greater interpretability can potentially come at the expense of predictive accuracy, highlighting an inherent trade-off that must be carefully managed in practice \parencite{Wang.2021}. 

Conversely, socio-psychological approaches challenge the purely technical framing of XAI, proposing that explanations must be tailored to human cognition and social expectations. Miller’s seminal work emphasizes that XAI explanations need to consider theories from social sciences -- particularly psychology -- and must be evaluated based on people's perception and acceptance, rather than metrics of interpretability \parencite{Miller.2019}. \enquote{Explanations are social. They are part of a conversation or interaction between the explainer and the receiver of the explanation} \parencite{Molnar.2025}. Therefore, interactions, cognitive capabilities, and biases of explanation recipients become central themes. Explanations need to be contextually appropriate to ensure reliability, acceptance, and usability \parencite{Miller.2019, Weitz.2021, Langer.2021}. A philosophy’s and cognitive science’s perspective shifts the emphasis from \enquote{faithfulness} \parencite{Paez.2019} to \enquote{human understanding.} \parencite{Paez.2019, Holzinger.2022b} What makes a sequence of technical statements count as an explanation is not simply that the statements are true, but that they satisfy human explanatory demands such as contrastivity, selectivity, and social grounding \parencite{Miller.2019}. This perspective criticizes the engineering view for conflating transparency with explainability: looking at a complex mechanism does not automatically produce understanding, especially for non-technical experts \parencite{Clinciu.2019}. Their preferred metrics focus on mental-model quality, user trust calibration, and the avoidance of cognitive biases \parencite{Wan.2022}. Especially the latter present severe problems in the effects of XAI explanations, because too many explanations may cause \enquote{user confusion} \parencite[255]{Bell.2022}, while improperly contextualized explanations or explanations that oppose the subject’s beliefs may be ignored (i.e., confirmation bias \parencite{Bauer.2023}).

Beyond user-centric viewpoints, a growing body of scholarship addresses ethical and governance-related concerns, considering XAI as a necessary element for auditing, accountability, and compliance with regulatory frameworks. Explainability, then, is not solely about user satisfaction or understanding; instead, it becomes a legally and ethically imperative capability of AI systems to demonstrate responsible technology usage, safeguard against bias or unfairness, and human oversight \parencite{Ehsan.2021, BarredoArrieta.2020}. XAI aligns closely with broader concepts such as AI Literacy and transparent AI, underscoring explainability as an essential foundation for trust, legitimacy, and the democratic governance of algorithmic technologies \parencite{Holzinger.2022b, Vilone.2021}. Accountability before regulatory institutions such as the EU’s AI Act \parencite{EuropeanCommission.2021} and the GDPR \parencite{EuropeanParliament.2016} require actionable vantage points for parties to exercise their legal rights \parencite{Metikos.2025}. From this perspective, explanations serve as a means to enforce individual and collective rights, including rebutting and contesting incorrect decisions, auditing systems for compliance, and assigning liability in cases of discriminatory harm \parencite{Speith.2022}. Importantly, what counts as a meaningful explanation becomes context- and audience-specific. A data-protection officer may demand statistical evidence that systematically disadvantaged groups are not exposed to disparate impact. In contrast, a job applicant wants a plain-language description of which changes to their CV would increase their chances of being invited \parencite{Langer.2021, Cambria.2023}. 

Scholars from organizational studies note that explanations are rarely consumed in a social vacuum. Deployment settings typically involve multiple roles, including developers, domain experts, frontline employees, and end users, each possessing distinct knowledge, power, and incentives \parencite{Cambria.2023, Wulff.2024}. Consequently, explanations need to be embedded in work routines, training programs, and governance structures; otherwise, even technically adequate explanations remain unused or misunderstood. Erasmus et al. \parencite{Erasmus.2021} demonstrate that explanations in practice are often negotiated activities: medical staff collectively interpret saliency maps by integrating them with prior domain knowledge, while simultaneously questioning their reliability. These findings resonate with organizational research on \enquote{sensemaking,} \parencite{Kaur.2022, Weick.1995} and they imply that evaluation metrics require social and interpretative uptake by their target audience. 

Beyond the conceptual debates, all disciplines recognize that XAI is a socio-technical endeavor. Engineers build the toolkits, philosophers and cognitive scientists articulate explanatory norms, legal experts translate them into enforceable rights, and organizations implement socio-technical infrastructures that align system behavior with human values. The current state of the art is audience-adaptive explanations that are distributed to and interpreted by humans \parencite{Ehsan.2021}. In controlled experiments, explanations framed in everyday language increased both understanding and calibrated trust among non-experts, compared with technical jargon. Here, especially representations as \enquote{virtual agents} or avatars created trust for end-users in AI systems and XAI methods \parencite{Weitz.2021}.

Although explanations of AI systems help to create understanding and trust, several drawbacks exist. Psychologists note that post-hoc methods can induce a dangerous illusion of understanding, reinforcing over-trust or confuse the recipients \parencite{Bell.2022}. Legal scholars add that post-hoc explanations may fail evidentiary standards because they do not necessarily reflect the genuine causal pathways that led to a decision \parencite{Speith.2022}. Another drawback is the accuracy-explainability trade-off: making models more interpretable may inevitably lower predictive accuracy \parencite{Bell.2022}. Finally, the relationship between XAI and AI literacy is still underresearched. Contextualized and embedded explanations in AI systems, on interfaces, and dashboards are potentially affected by individual competencies in understanding and handling AI, as any explanation must be situated within the context of the AI function. For global explanations of models or local explanations of individual system results, knowledge, for example, about the basic functioning of AI, the training process, or the weighting of features, plays an equally important role as the critical ability to evaluate AI ethically, to acknowledge the possibility of biased data sets, or to recognize AI in the first place.

\subsection{AI Literacy}
AI literacy has gained attention as a critical competency for navigating an increasingly AI-driven world. Unlike traditional digital literacy, which focused on basic operational skills \parencite[][]{Bassellier.2003}, AI literacy integrates technical knowledge of machine learning models and algorithms with higher-order cognitive abilities, ethical awareness, and socio-emotional skills. Early conceptualizations of AI literacy positioned it along a continuum from digital literacy toward a distinct, multifaceted proficiency tailored to AI contexts \parencite{Biagini.2024}. 

The relevance of AI literacy spans personal, professional, and societal domains. At the individual level, AI literacy enables users to accurately interpret AI-generated information, thereby reducing their susceptibility to misinformation or biased outputs. For instance, understanding algorithmic recommendation systems allows HR managers to critically assess application rankings or how talent development courses and career training are suggested \parencite{Ng.2021}. In professional settings, practitioners equipped with AI literacy can leverage AI tools to enhance productivity, innovation, and decision-making. Healthcare professionals, for example, must interpret diagnostic AI predictions in conjunction with clinical judgment to ensure patient safety and trust \parencite{Biagini.2024}. From a societal perspective, AI literacy underpins democratic participation in debates on legal regulation, privacy concerns, and social equity. Citizens with an understanding of AI ethics and critical appraisal are better positioned to advocate for fair data practices and algorithmic accountability \parencite{Almatrafi.2024, Ng.2024}. Educationally, integrating AI literacy into curricula fosters lifelong learning and prepares future generations to adapt to rapid technological change. Without such competencies, individuals and institutions risk misusing AI, perpetuating bias, and failing to anticipate unintended consequences \parencite{Biagini.2024, Ng.2021, Jia.2025}.

Recent scholarship has articulated several frameworks for AI literacy, each emphasizing different dimensions and target audiences. \textcite{Almatrafi.2024} systematically review existing research and propose six constructs: Recognize, Know and Understand, Use and Apply, Evaluate, Create, and Navigate Ethically. \textcite{Ng.2024} introduced the AI Literacy Questionnaire (AILQ), capturing affective, behavioral, cognitive, and ethical dimensions to assess learners’ attitudes, actions, knowledge, and moral reasoning in interacting with AI. \textcite{Laupichler.2023} propose the SNAIL model, which segments AI literacy for non-experts into Technical Understanding, Critical Appraisal, and Practical Application, emphasizing real-world skills and reflective evaluation. Earlier definitions similarly combined Know \& Understand, Apply, Evaluate \& Create, and AI Ethics, underlining the integration of foundational knowledge with creative and ethical judgment \parencite{Ng.2021}. Other models have extended the scope of AI literacy to include psychological competencies. The MAILS scale merges traditional facets of  Use \& Apply, Understand, Detect, and AI Ethics with Self-Efficacy, Problem-Solving, and Emotion Regulation, reflecting the role of confidence and emotional control in AI interactions \parencite{Carolus.2023}. Biagini advocates a multidimensional perspective that focuses on individuals’ self-perception of their cognitive, affective, behavioral, and ethical competencies \parencite{Biagini.2024}. \textcite{Pinski.2024} scrutinize socio-technical competencies and highlight human-AI collaboration skills that are crucial for professional contexts. 

Synthesizing these frameworks yields a broad, operational definition of AI literacy: the integrated set of knowledge, skills, attitudes, and ethical sensibilities that enable individuals to understand how AI systems function, apply AI tools effectively, critically appraise their capabilities and limitations, and navigate moral and societal implications responsibly. This definition encompasses five core dimensions:
\begin{itemize}
	\item Technical Knowledge: Grasping AI principles, data processes, and algorithmic logic \parencite{Almatrafi.2024, Laupichler.2023}.
	\item Application Skills: Deploying AI tools to solve domain-specific problems and generate new solutions \parencite{Ng.2021, Carolus.2023}.
	\item Critical Evaluation: Assessing AI outputs for validity, bias, and reliability \parencite{Almatrafi.2024, Laupichler.2023}.
	\item Ethical and Societal Implications: Recognizing potential harms, fairness issues, and societal impacts, and making moral judgments accordingly \parencite{Ng.2024, Biagini.2024, Laupichler.2023}.
	\item Psychological Competencies: Cultivating self-efficacy, emotional regulation, and adaptive problem-solving in AI interactions \parencite{Carolus.2023, Biagini.2024}.   
\end{itemize}
Investigations into AI literacy within professional groups underscore the need for domain-specific frameworks and assessments. In the educational sector, teacher preparation programs have begun to incorporate AI literacy modules, blending technical workshops on AI tools with ethical case studies to develop educators’ critical and pedagogical competencies \parencite{Ng.2024, Lintner.2024, Almatrafi.2024}. The SNAIL model explicitly assesses non-experts -- people without formal training in information science, IT, or AI \parencite{Laupichler.2023, Laupichler.2023b}. For executives, a study finds that AI literacy of the top management affects the company’s AI orientation and successful implementation \parencite{Pinski.2024}. AI literacy among healthcare professionals requires a combination of technical training and ethical reflection when integrating AI diagnostics into clinical workflows \parencite{Lintner.2024, Panagoulias.2024}.

For our experiment, we follow the approach of Laupichler et al. \parencite{Laupichler.2023}, who distinguish three dimensions of AI literacy and operationalize a scale with three sub-scales: \textit{technical understanding} (TU), \textit{critical appraisal} (CA), and \textit{practical application} (PA). The first dimension encompasses knowledge about machine learning processes and the technical functions that underpin AI systems. The second measures the ability to critically evaluate AI in terms of ethics, security, and privacy considerations. The last focuses on recognizing and applying AI-supported methods in real-life situations. Their focus on non-technical experts resonates with our surveyed HR managers, who need both technical and, even more so, critical understanding of AI technologies in their everyday work.

\subsection{Research gap}
Scholars have only recently begun to systematically compare how individuals with varying degrees of AI literacy or domain expertise interpret, trust, and utilize explanations. Chromik et al. \parencite{Chromik.2021} demonstrate that educated lay users, when exploring Shapley-based local explanations, initially experience high confidence, but soon encounter an “illusion of explanatory depth,” overestimating their overall understanding of the model. Interactive reflection only partly closes the gap between perceived and actual understanding. Ehsan et al. \parencite{Ehsan.2024} invited participants with and without an AI background to evaluate AI decisions. Narrating situational “why” reasons behind an AI’s decisions generated greater perceived openness and confidence among novices compared to providing simple “what” explanations. Numerical representations of the reasoning process (as in transparent AI systems) benefited only experts, highlighting the need for explanations tailored to different levels of AI literacy.

Ford and Keane \parencite{Ford.2023} found that domain expertise regarding the content to be explained is crucial. Experts could use explanations such as examples or visual cues to identify misclassifications, whereas non-experts derived limited benefit from these explanations. Complementing these findings, Jansen et al. \parencite{Jansen.2024} introduced a “Visual Map” that integrates SHAP, counterfactual, and decision-tree outputs into a narrative framework. Participants with lower AI literacy reported reduced cognitive load and increased satisfaction compared to more abstract baselines, while participants with higher literacy levels evaluated all methods more evenly. Kühl et al. \parencite{Kuhl.2023a} observed that compliance with AI explanations depends on the type of explanation and a person's level of AI literacy. Overall, XAI nudges judgments in favor of the AI, but highly literate users become selectively critical when exposed to model weaknesses. 

Collectively, these studies indicate that domain expertise and AI literacy shape both the subjective perception and objective understanding influenced by XAI. Furthermore, mismatches in the granularity of explanations can lead to misplaced confidence or unwarranted skepticism, underscoring the need for personalized or adaptive explanation strategies -- such as interactive probes, contextual visuals, or audience-specific wording -- to support trustworthy, contextually informed decision-making across diverse user groups. Implicitly, these studies suggest that interpreting and understanding AI explanations require domain-specific contexts. In addition to domain-specific knowledge, AI literacy is essential. 

This is particularly relevant for AI tools in HR: adequate explanations must align with HR-specific knowledge requirements, and users must possess sufficient AI literacy to employ them effectively. We identify a research gap regarding the specific effects of AI literacy on HR managers' interpretation of XAI components. As a professional but non-technical group, HR managers remain under-researched in this area, and empirical data on the effects and strengths of AI literacy within XAI contexts is limited. Therefore, our research contributes to the understanding of how HR managers engage with XAI and how varying levels of AI literacy affect their subjective and objective interpretations of explainable AI in HR settings.

\section{Research Design and Methods}
\label{sec:researchdesign}
The experiment was part of the research project \enquote{TranKI -- Standards for transparent AI}\footnote{Funding provided by Hans-Boeckler-Foundation. Grant-Number: 2022-797-2. Project duration: 10/2023--09/2026.}
research project, we investigated the potential of XAI in AI-based HRM software and its effects on HR managers. In a structured survey, we collected data from 427 HR managers in Germany regarding their attitudes towards AI, their level of AI literacy, and their organizational backgrounds. The second section of the survey implemented an experimental design: participants reviewed HR dashboards in both a standard version and an enhanced version incorporating XAI explanations. They evaluated each dashboard's impact on their trust in the interface and its data, perceived usefulness, and their ability to act on the information presented. Additionally, participants responded to statements about the dashboards’ content, allowing for objective assessment of their understanding. This dual approach enabled us to capture both subjective experiences and objective comprehension of dashboards with and without explanatory features. After removing implausible cases, 410 valid responses remained. 

Data collection was managed by an ISO 20252:2019-certified sampling provider and fielded in February 2025. Participants were incentivised to take part in the study. Prior to launch, the questionnaire was pre-tested with 15 individuals in December 2024. The data was analyzed in R using (among others) the \textsc{Psych} and the \textsc{Mediation} packages \parencite{Revelle.2007, Tingley.2009}.

\subsection{Sample structure}
Table~\ref{tab:sample} describes the structure of our sample. Although additional gender categories and an open field for self-identification were provided, the respondents only opted for male/female. The average age of respondents was 45 years, with a mean of 13.3 years of vocational and professional experience in HR. The mean net monthly income is \EUR{3,173}. Compared to men, women in our sample are on average five years younger and have almost four years less professional experience. 

\begin{table}[!tbp] \centering \small
	\caption{Overview of the sample structure} 
	\label{tab:sample} 
	\begin{tabularx}{\textwidth}{XXcccccc} 
		\toprule
		\textbf{Info} && \multicolumn{2}{c}{\textbf{Female}} & \multicolumn{2}{c}{\textbf{Male}} & \multicolumn{2}{c}{\textbf{Absolute}}\\ 
		\midrule
		 && $n$ &  $\%$ & $n$ & $\%$ &  $n$	& $\%$\\ 
		 \cmidrule(lr){3-4} \cmidrule(lr){5-6} \cmidrule(lr){7-8}
		Gender && 253	& 61.71	&157	& 38.29	& 410	& 100\\
		Managerial responsibility && 124	& 49.01	& 112	& 71.34	& 236	& 57.56\\
		Income (\EUR{}\,) && 2809	& 88.53	& 3760	& 118.50	& 3173 & 100\\
		Work experience (years) && 11.81	& 88.73	& 15.72	& 118.10	& 13.31 & 100\\
		\cmidrule(lr){1-8}
		Age & $\leq 25$ & 6	& 66.66	& 3	& 33.33	& 9	& 2.20\\
			& $\leq 35$ & 66	& 71.74	& 26	& 28.26	& 92	& 22.44\\
			& $\leq 45$ & 79	& 66.95	& 39	& 33.05	& 118	& 28.78\\
			& $\leq 55$ & 49	& 55.06	& 40	& 44.94	& 89	& 21.71\\
			& $> 55$ & 53	& 51.96	& 49	& 49.04	& 102	& 24.88\\
					\cmidrule(lr){1-8}
		Joblevel & entry & 94	& 75.20	& 31	& 24.80	& 125	& 100\\
		& intermediate & 98	& 59.04	& 68	& 40.96	& 166	& 100\\
		& top management & 43	& 46.24	& 50	& 53.76	& 93	& 100\\
		& missings & 17	& 70.83	& 9	& 29.17	& 24	& 100\\
			
		\bottomrule
	\end{tabularx} 
\end{table} 
%In terms of leadership, 71.3\,\% of male respondents ($N=112$) report holding managerial responsibilities, whereas this proportion is 49.0\,\% among women ($N=124$).
Respondents were also asked which HR functions in their organizations are supported by AI technologies. AI is mainly used for candidate matching, workforce planning, productivity monitoring, optimization of career sites and job postings, talent development, and as virtual assistants. However, 20.2\,\% of respondents (N=82) state that their employers do not use AI tools in HR functions. 

Furthermore, the survey explored organizational motivations for integrating AI in HRM. Participants evaluated the importance of four objectives: rationalization, increased transparency, improved quality of work, and predictive analytics. The results indicate that most respondents primarily associate their employers’ use of AI with rationalization and efficiency gains, while analytical and predictive objectives -- central to HR analytics -- are less important \parencite{Wirges.2023}. 

Our sample is mainly composed of employees from larger organizations: 45.1\,\% work in companies with 500 or more staff, and almost 78\,\% are employed by firms with over 100 employees. This sample composition is advantageous for investigating AI applications, such as in recruiting, since sophisticated AI solutions are more effective in organizations above a certain size threshold. Moreover, larger firms typically have institutionalized HR departments with differentiated roles and responsibilities, while small and medium sized enterprises face a substantially smaller throughput of applications or employee cases.

\subsection{Indices and Indices' measurment quality}
In our survey, respondents were asked to self-assess their AI literacy. For this purpose, we employed the SNAIL scale developed by Laupichler et al. \parencite{Laupichler.2023}. HR managers are typically classified as non-technical specialists, although the increasing implementation of digital e-HRM and HRIS systems has gradually elevated the technical competencies required in this field. Recent AI-driven transformations -- such as HR analytics and people analytics -- have further heightened the demand for data analysts within HR departments \parencite{Loscher.2022}. In qualitative interviews with several HR executives, a recurring sentiment was phrased: \enquote{HR managers are no techies}, highlighting both the current lack of in-depth technical expertise and the growing necessity for targeted training to keep pace with technological change in HRM.

We operationalized AI literacy according to Laupichler et al as three dimensions: technical understanding, critical appraisal, and practical application. For the survey we used the German translation of 15 items (five per dimension) that were proposed in the supplementary materials of \parencite{Laupichler.2023a}. Table~\ref{tab:items} shows the items that we included in the survey in their English translation and respective item statistics.

\begin{table}[!tbp] \centering \small
	\caption{Selected items from \parencite{Laupichler.2023, Laupichler.2023a} and individual item statistics} 
	\label{tab:items} 
	\begin{tabularx}{\textwidth}{cXcccc} 
		\toprule
		\textbf{Item} & \textbf{Statement: \textit{I can \dots}}	&	\textbf{Mean (SD)}	&	\textbf{Item total r}	& \textbf{$\alpha$ if dropped}\\ 
		\midrule
    TU 1 & explain how AI applications make decisions. & $2.92$ ($1.28$) & $0.80$ & $0.90$ \\ 
TU 2 & explain the difference between general (or strong) and narrow (or weak) artificial intelligence. & $2.72$ ($1.31$) & $0.80$ & $0.90$ \\ 
TU 3 & explain how machine learning works at a general level. & $2.85$ ($1.29$) & $0.81$ & $0.90$ \\ 
TU 4 & describe the concept of explainable AI. & $2.88$ ($1.29$) & $0.79$ & $0.90$ \\ 
TU 5 & evaluate whether media representations of AI (e.g., in movies or video games) go beyond the current capabilities of AI technologies. & $2.89$ ($1.22$) & $0.76$ & $0.91$ \\ 
\cmidrule(lr){1-5}
CA 1 & explain why data privacy must be considered when developing and using artificial intelligence applications. & $3.46$ ($1.23$) & $0.72$ & $0.88$ \\ 
CA 2 & identify ethical issues surrounding artificial intelligence. & $3.28$ ($1.19$) & $0.74$ & $0.88$ \\ 
CA 3 & name weaknesses of artificial intelligence. & $3.23$ ($1.20$) & $0.74$ & $0.88$ \\ 
CA 4 & describe potential legal problems that may arise when using artificial intelligence. & $3.16$ ($1.25$) & $0.75$ & $0.87$ \\ 
CA 5 & explain why data plays an important role in the development and application of artificial intelligence. & $3.33$ ($1.22$) & $0.78$ & $0.87$ \\ 
\cmidrule(lr){1-5}
PA 1 & give examples from my daily life (personal or professional) where I might be in contact with artificial intelligence. & $3.31$ ($1.23$) & $0.71$ & $0.87$ \\ 
PA 2 & tell if the technologies I use are supported by artificial intelligence. & $3.04$ ($1.24$) & $0.75$ & $0.86$ \\ 
PA 3 & assess if a problem in my field can and should be solved with artificial intelligence methods. & $3.10$ ($1.22$) & $0.76$ & $0.86$ \\ 
PA 4 & name applications in which AI-assisted natural language processing/understanding is used. & $2.80$ ($1.31$) & $0.72$ & $0.87$ \\ 
PA 5 & critically evaluate the implications of artificial intelligence applications in at least one subject area. & $3.25$ ($1.21$) & $0.72$ & $0.87$ \\ 
		\bottomrule
	\end{tabularx} 
\end{table} 
The factor analysis of the items confirmed the quality of the index and was in line with Laupichler et al.'s research \parencite{Laupichler.2023}. Table~\ref{tab:ailit} shows high Cronbach's $\alpha$ for the three dimensions TU, CA, and PA. All subscales demonstrated excellent internal consistency, with Cronbach's $\alpha$ values of $0.92$ for TU, $0.90$ for CA, and $0.89$ for PA, indicating high reliability across the instrument. Item-total correlations ranged from $0.71$ to $0.81$, suggesting that individual items are strongly related to their subscales. Mean scores for the subscales reflected moderate levels of AI literacy within the sample, with slightly higher proficiency observed in critical appraisal, and lower proficiency in technical understanding, mirroring the cited interview statement above. Additionally, Table~\ref{tab:items} shows that no single item, if removed, would substantially increase the reliability coefficients, further supporting the robustness and quality of the measure.

Subjective assessment was measured by answering five items (5-point Likert scale): \enquote{The information is trustworthy}, \enquote{The information is transparent}, \enquote{The information is understandable}, \enquote{The information is useful}, and \enquote{I can act on the basis of the information}. The indices showed high Cronbach's $\alpha$ values of $0.88$, $0.92$, and $0.89$ for experiment 1 to 3.

\begin{table}[!tbp] \centering \small
	\caption{Overview of the index AI Literacy} 
	\label{tab:ailit} 
	\begin{tabularx}{0.70\textwidth}{cccXc} 
		\toprule
		\textbf{Scale} & \textbf{No. Items} & \textbf{Cronbach's $\alpha$} & \textbf{Mean (SD)} & \textbf{$mean~(r_{it.corr})$}\\ 
		\midrule
		TU	&	5	&	$0.92$	&	$2.85$ ($1.28$)	&	$0.79$\\
		CA	&	5	&	$0.90$	&	$3.29$ ($1.22$)	&	$0.75$\\
		PA	&	5	&	$0.89$	&	$3.10$ ($1.24$)	&	$0.73$\\
		\bottomrule
	\end{tabularx} 
\end{table} 

\subsection{Experimental design, dashboard stimuli, and randomization}
To evaluate the influence of XAI features on HR managers’ decision-making, our experiment was grounded in the close reconstruction and enhancement of authentic HR software dashboards. We began by methodically researching real-world dashboards from reputable HR software developers, systematically collecting and analyzing publicly available screenshots, demonstrations, and marketing materials. This review revealed that most commercial interfaces, despite leveraging AI-driven recommendations, offered minimal transparency about how rankings were determined, lacked explanations of decision criteria, and rarely notified users that outputs were AI-generated. This first finding urges that HR software requires transparency and explanations per se to inform HR managers adequately. 

\begin{figure}
	\begin{subfigure}{0.425\textwidth}
		\includegraphics[width=\textwidth]{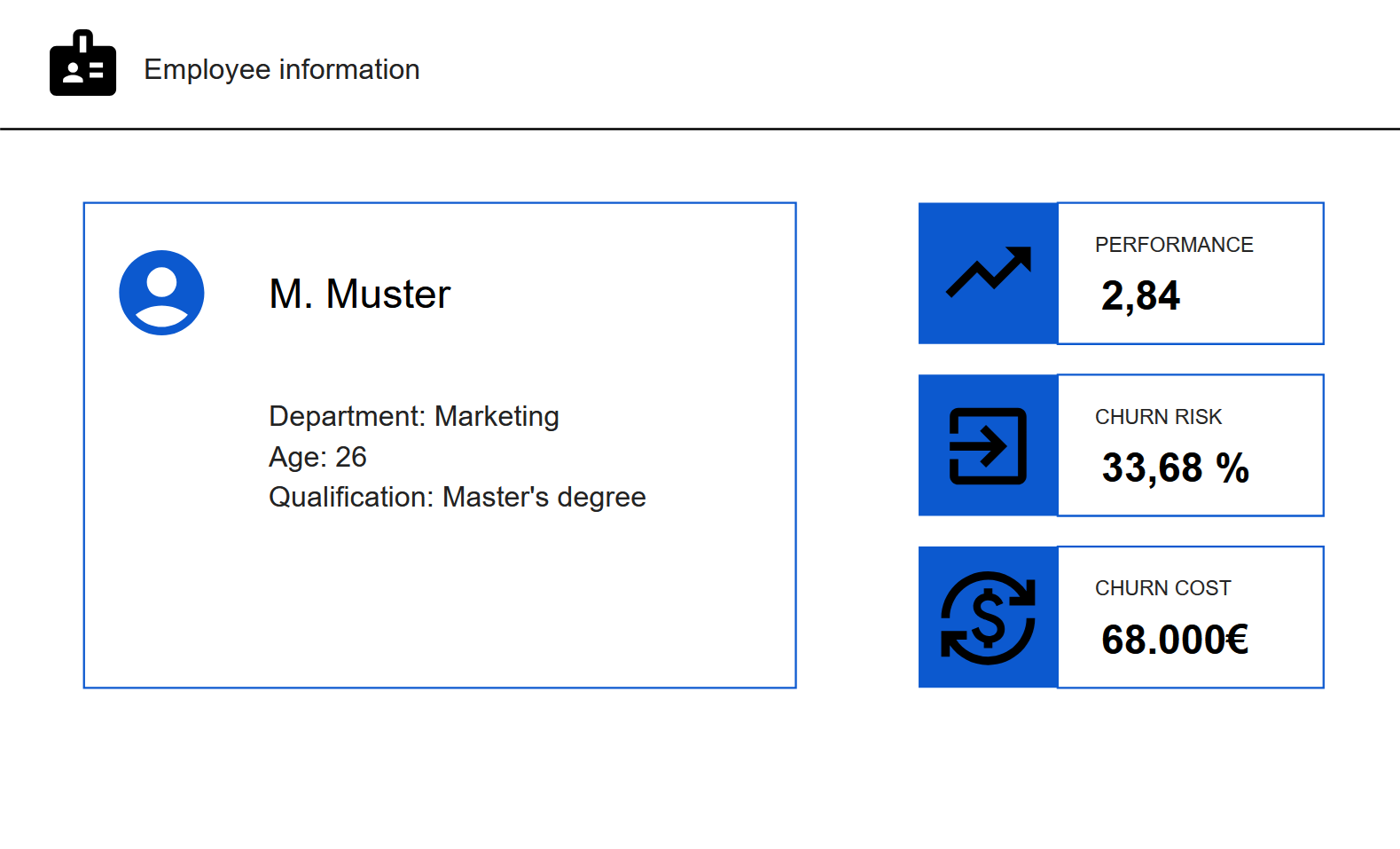}
		\caption{Baseline UI}
	\end{subfigure}
	\hfill
	\begin{subfigure}{0.535\textwidth}
		\includegraphics[width=\textwidth]{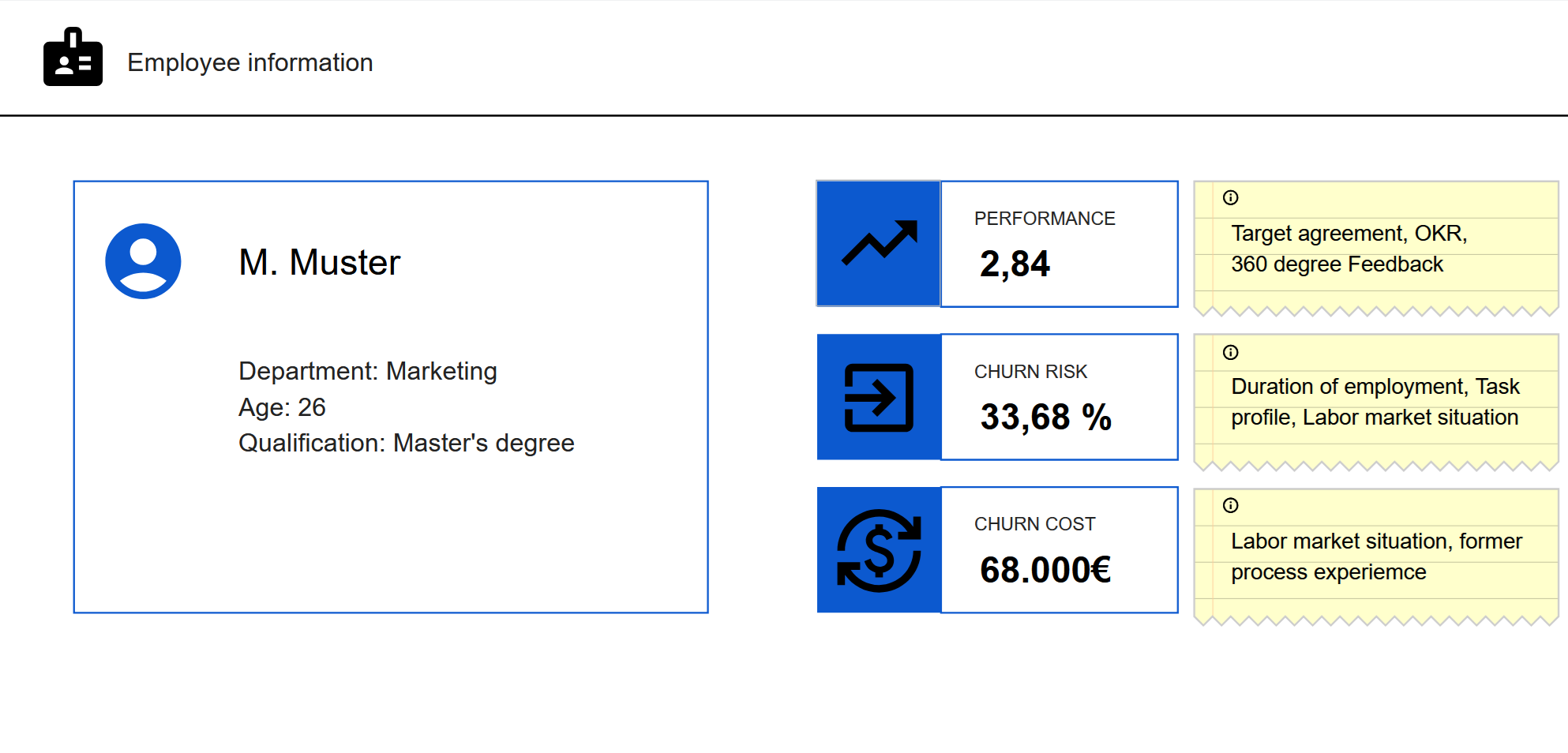}
		\caption{Important features UI}
	\end{subfigure}
	\caption{Recreated interface of a performance and churn risk analysis tool. Without explanations (a), and with influencing factors (feature importance) (b).}
	\label{fig:exp1}
	%\Description{Two dashboards for experiment 1 showing on the left a baseline version without explanations. Metrics and resutls are not explained. On the right, the same dashboard is extended with textual explanations on the data that produced the results.}
\end{figure}

\begin{figure}
	\begin{subfigure}{0.48\textwidth}
		\includegraphics[width=\textwidth]{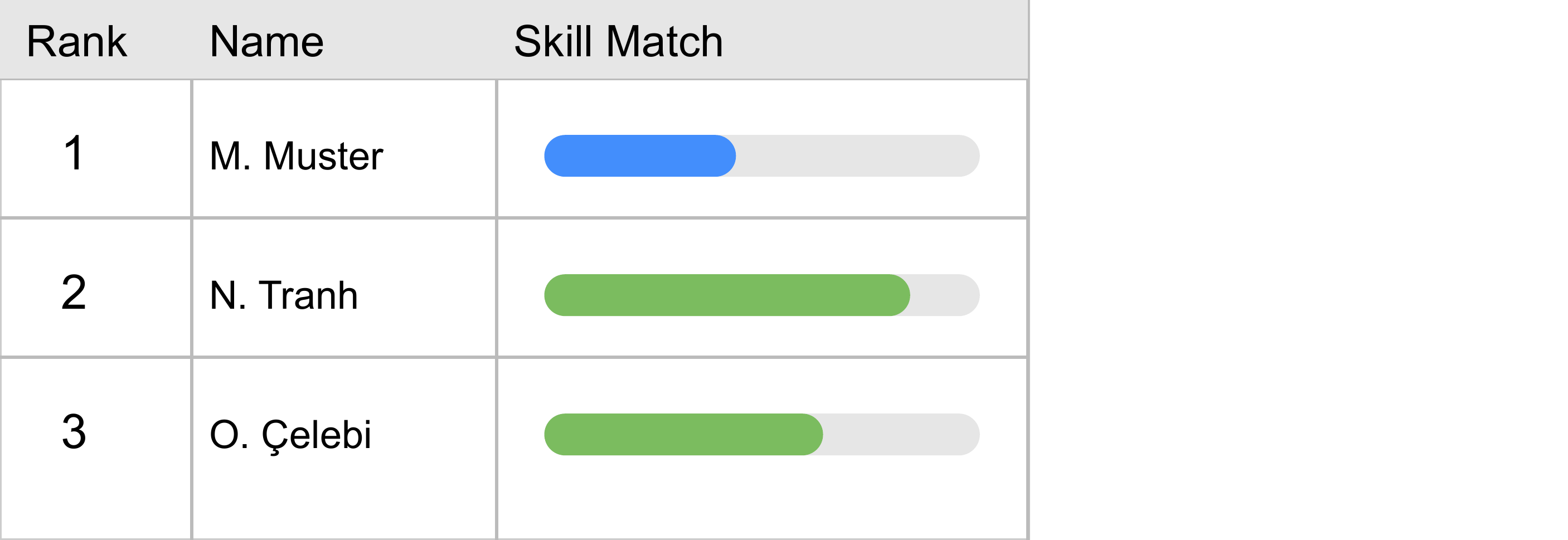}
		\caption{Baseline UI}
	\end{subfigure}
	\hfill
	\begin{subfigure}{0.48\textwidth}
		\includegraphics[width=\textwidth]{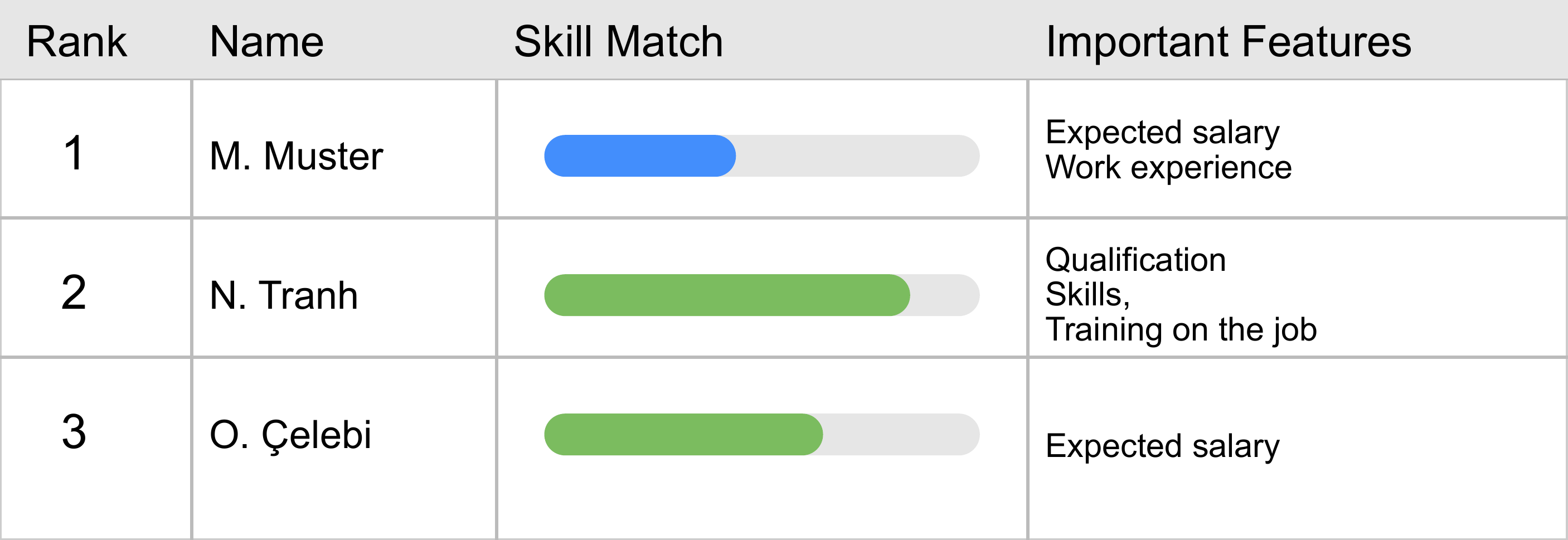}
		\caption{Important features UI}
	\end{subfigure}
	\begin{subfigure}{0.48\textwidth}
		\includegraphics[width=\textwidth]{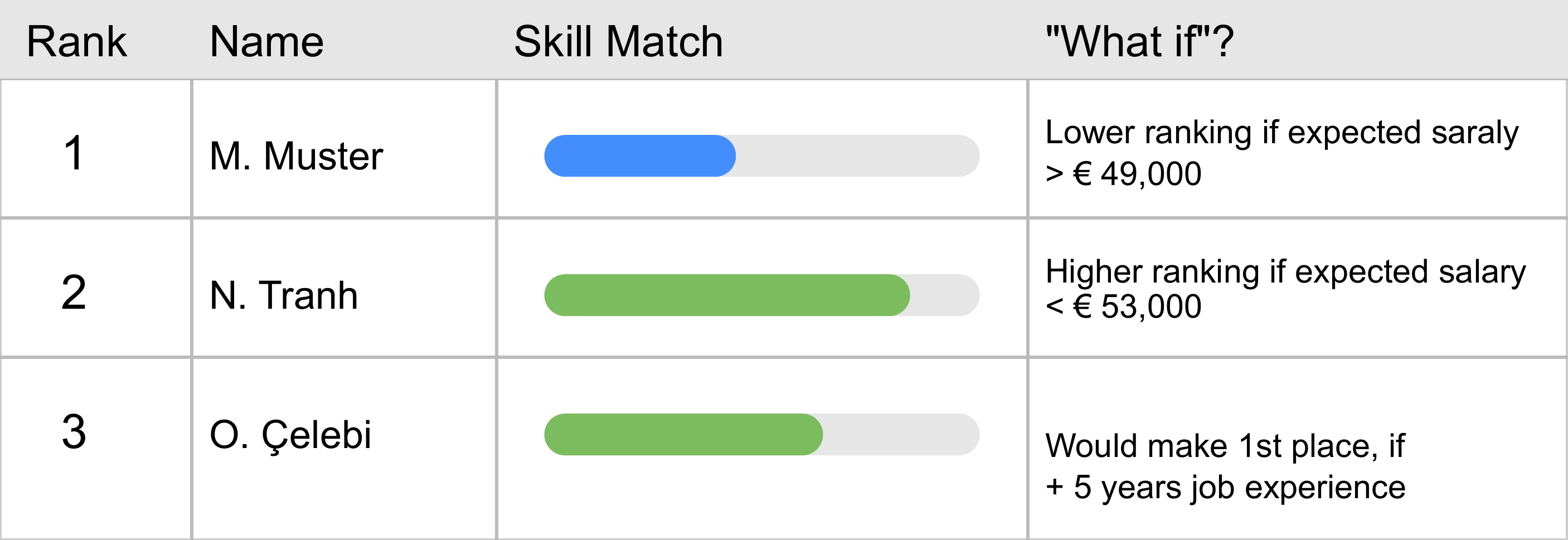}
		\caption{What-if scenario UI}
	\end{subfigure}
	\hfill
	\begin{subfigure}{0.48\textwidth}
		\includegraphics[width=\textwidth]{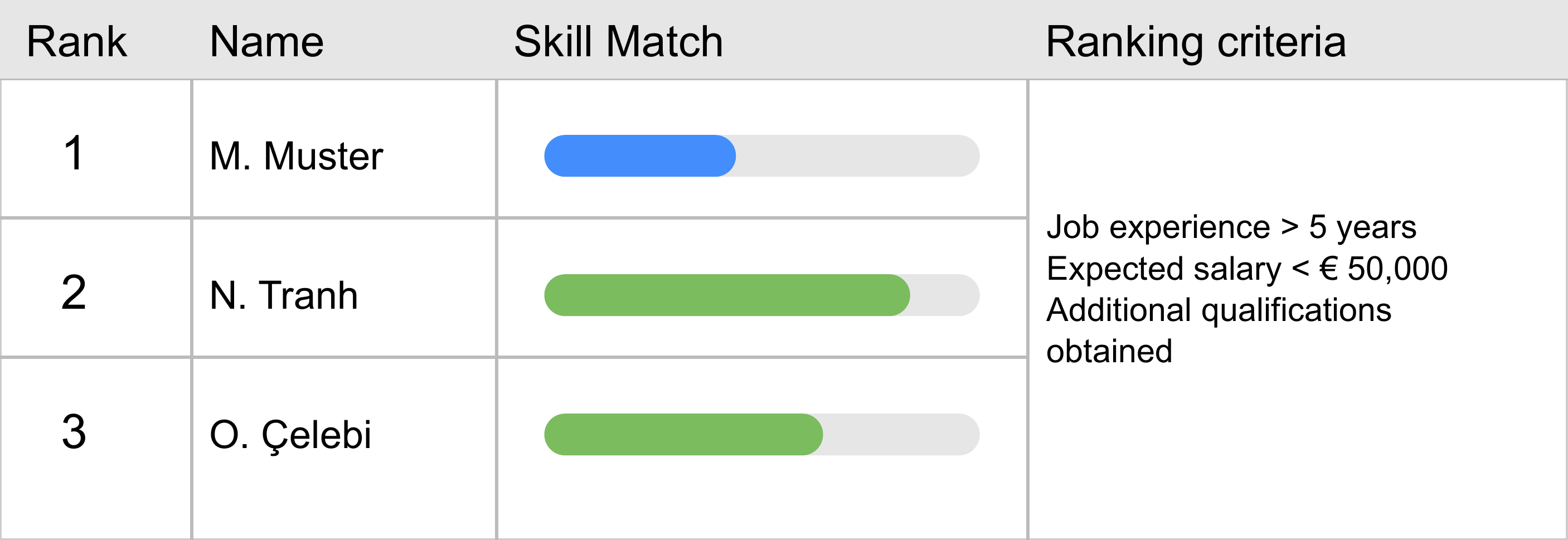}
		\caption{Model criteria UI}
	\end{subfigure}
	\caption{Recreated parts of the interface of a application ranking tool. Without explanations (a), with important features (feature importance) (b), what-if scenarios (counterfactuals) (c), and ranking criteria (model criteria) (d).}
	\label{fig:exp2}
	%\Description{Four dashboards for experiment 2. The initial baseline dashboard shows a ranking where the first candidate has a lower score than the second and third. The three other dashboards give different explanations for this ranking. They show: important features, counterfactuals, and global model criteria.}
\end{figure}

\begin{figure}
	\begin{subfigure}{0.275\textwidth}
		\includegraphics[height=200pt]{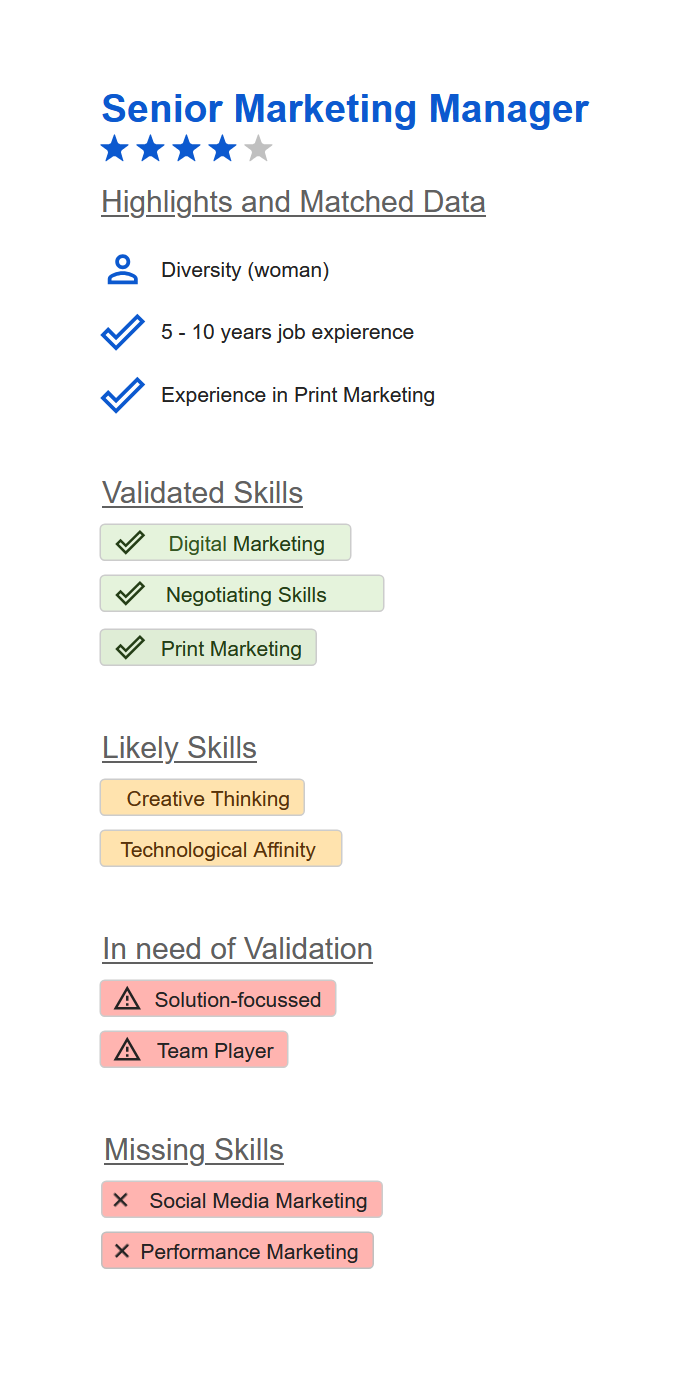}
		\caption{Baseline UI}
	\end{subfigure}
	\begin{subfigure}{0.33\textwidth}
		\includegraphics[height=200pt]{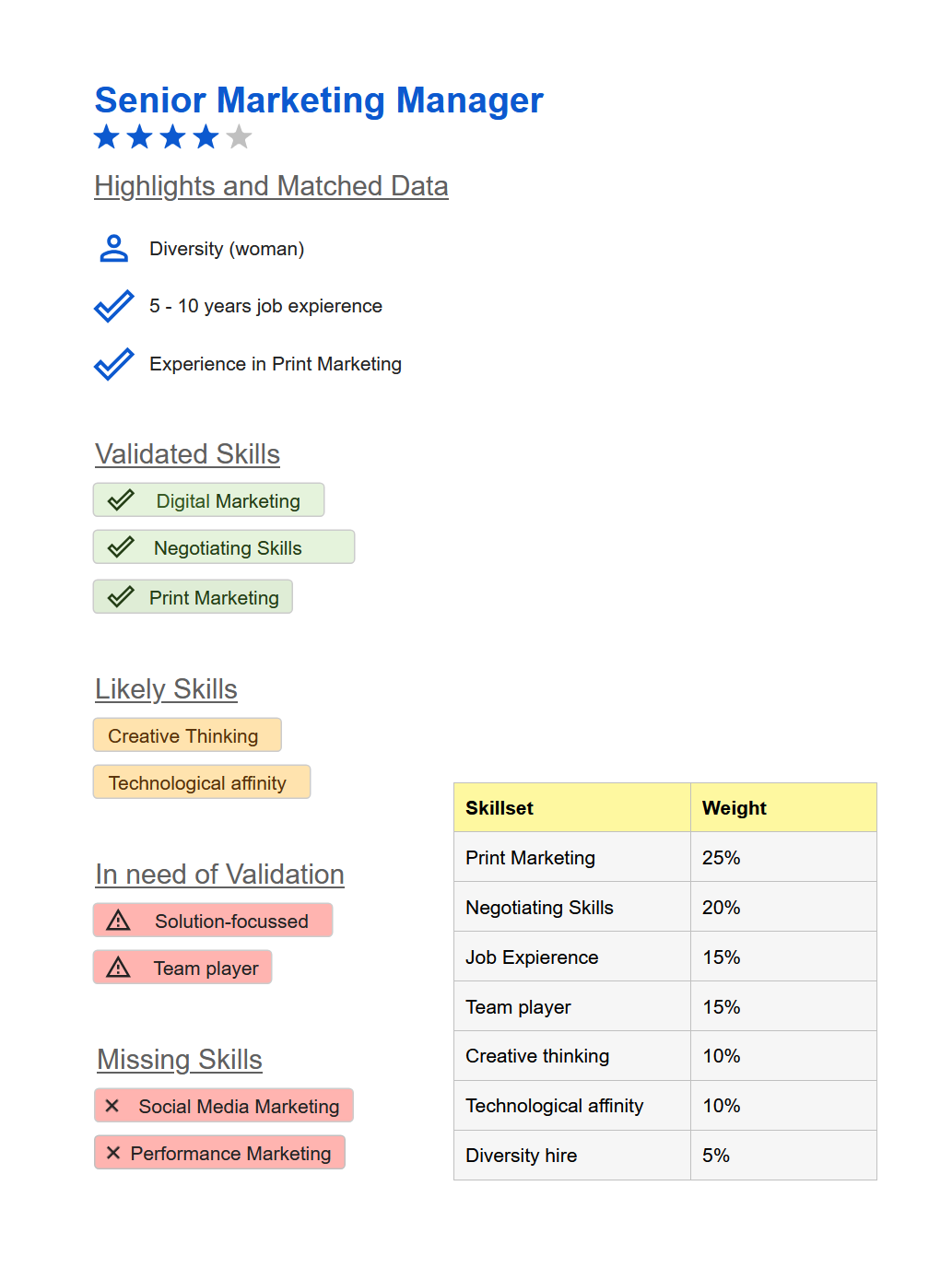}
		\caption{Important features UI}
	\end{subfigure}
	\begin{subfigure}{0.33\textwidth}
		\includegraphics[height=200pt]{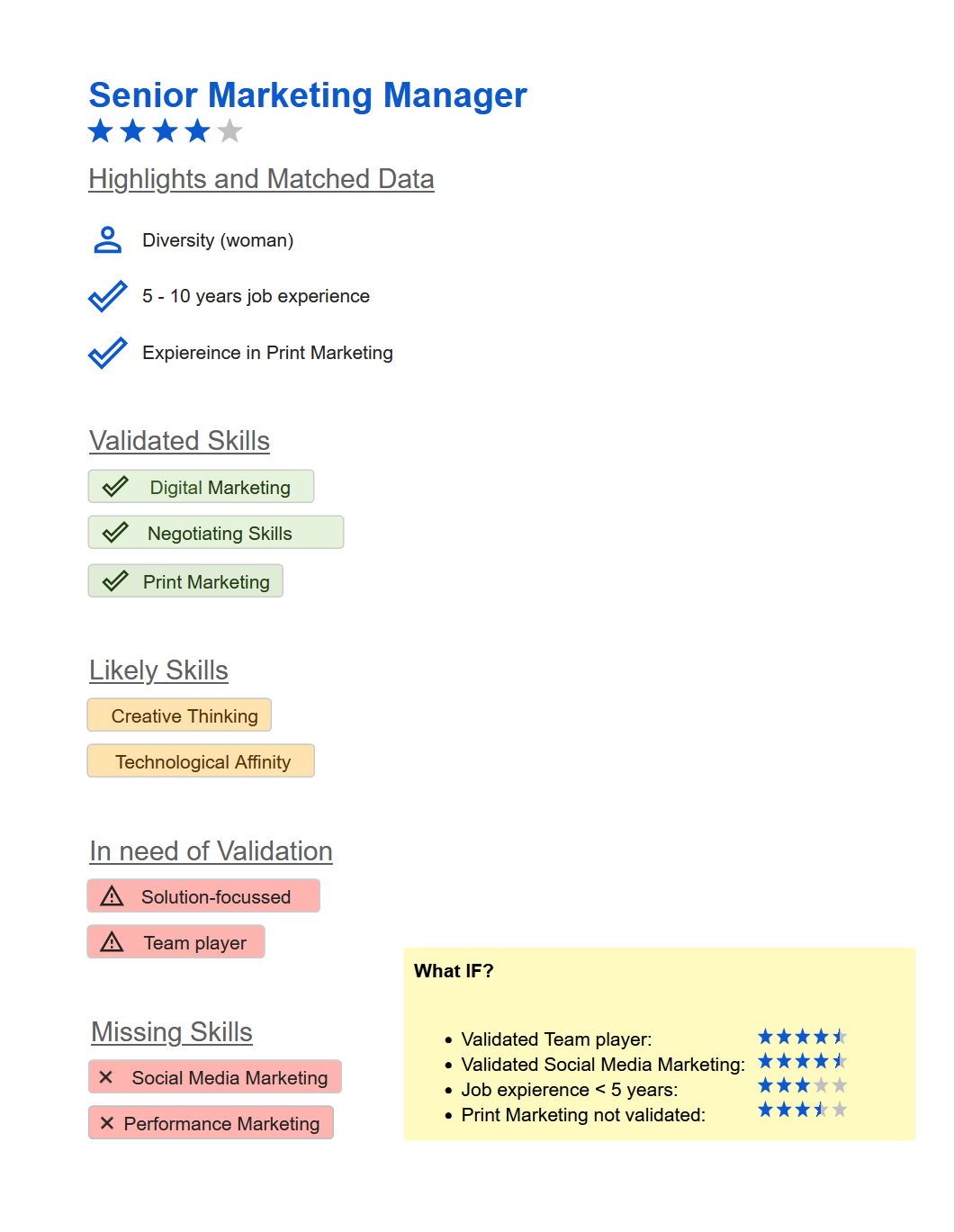}
		\caption{What-if scenario UI}
	\end{subfigure}
	\caption{Recreated parts of the interface of a CV parsing and matching tool. Without explanations (a), with influencing factors (feature importance) (b), and what-if scenarios (counterfactuals) (c).}
	\label{fig:exp3}
	%\Description{Three dashboards for experiment 3 showing a mobile app like dashboard of a CV matching program. The baseline versions rates the CV with four of five stars and offers insight into validated skills, likely skills, and skills that are either missing or in need of validation. The other two dashboards offer explanations to contextualize the AI decision: important factors and counterfactuals.}
\end{figure}

We accurately rebuild three baseline dashboards with the design tool \textsc{Moqups} to authentically mirror typical features for in-practice HR tools, including metrics, rank orders, grades, or skill matches. We then extended these dashboards with XAI UI elements: (1) visualization of key features influencing each recommendation, (2) counterfactual explanations identifying changes needed to alter outcomes, and (3) summaries describing the AI model’s decision logic (model criteria). The first experiment presented a HR performance and retention tool (Figure~\ref{fig:exp1}a) and an extended version with \textsc{Important features} (Figure~\ref{fig:exp1}b). Experiment~2  scrutinized explanations of an AI-generated ranking with all three explanation types (Figure~\ref{fig:exp2}a-d). Experiment~3 displayed a CV matching tool that evaluated the fit of a resume (Figure~\ref{fig:exp3}a). Its variations showed important features and counterfactual explanations (Figure~\ref{fig:exp3}b-c).

Every candidate participated in each experiment. For experiment 2 and 3 the participants were randomized into groups according to the different XAI elements. This allows to compare the effectiveness of different dashboard extensions against the baseline UI  and to compare the explanations against each other. Randomizing the sample prevents selection bias, confounding, and systematic differences between experimental groups.

The randomization of the experimental groups in experiment 2 was successful with respect to the control variable AI literacy (Kruskal-Wallis test $p = .725$). However, significant differences were observed between the experimental groups in the baseline measurement of the index for subjective perception ($p = .033$), but non significant differences for objective understanding ($p = .543$). Such discrepancies may arise despite randomization due to random variation. Experiment 3 shows a successful randomisation for the control variable AI literacy (Kruskal-Wallis test $p = .052$), for subjective perception (Kruskal-Wallis test $p = .606$), and objective understanding (Kruskal-Wallis test $p = .729$). %To avoid confounding the analysis of intervention effects with pre-existing differences, the baseline values were included as covariates in all main effect tests.

\section{Results}
\label{sec:results}
\subsection{AI literacy's impact on subjective perception and objective understanding of XAI elements}
At first, we interpret AI literacy effects on subjective perception and objective understanding of AI-based tools and their interfaces by HR managers. Table~\ref{tab:results} summarizes the results for three experiments.

\begin{table}[!tbp] \centering \small
	\caption{Overview of the experimental results. Subjective perception corresponds to mean score on a 5-point Likert scale. Objective understanding corresponds to percentage of correct responses. Statistical significance was assessed using Wilcoxon signed-rank tests ($^{*} p \leq .05$, $^{**} p \leq .01$, $^{***} p \leq .001$).} 
	\label{tab:results} 
	\begin{tabularx}{0.9\textwidth}{cXlllll} 
		\toprule
		\textbf{Exp.} & \textbf{Stimulus} & \textbf{AI Literacy} & \multicolumn{2}{c}{\textbf{subjective  (mean)}} & \multicolumn{2}{c}{\textbf{objective (mean $\%$)}}\\ 
		\midrule
		&&& pre & post & pre & post \\
		\cmidrule(lr){4-5}\cmidrule(lr){6-7}
		1 & Important features & low & 2.97 & 2.93 &53.53 &58.08$^{*}$\\
		&  & medium & 3.31 & 3.34 &42.78 & 48.26$^{***}$\\
		&  & high & 3.84 & 3.87 & 30.60 & 43.18$^{***}$\\
		\cmidrule(lr){1-7}
		2 & Important features & low & 2.62 & 2.83 & 53.94 & 49.70\\
		&  & medium & 2.99 & 3.19$^{**}$ & 55.09 & 58.95\\
		&  & high & 3.57 & 3.80$^{*}$ & 39.57 & 66.96$^{***}$\\
		 & What if? & low & 2.20 & 2.40 & 58.57 & 47.1$^{*}$\\
		&  & medium & 2.76 & 3.03$^{**}$ & 51.76 & 46.47\\
		&  & high & 3.31 & 3.68$^{*}$ & 45.71 & 50.95\\
		& Model criteria & low & 2.65 & 2.69 & 54.67 & 43.33$^{*}$\\
		&  & medium & 2.56 & 2.92$^{***}$ & 53.67 & 44.00$^{**}$\\
		&  & high & 3.37 & 3.61$^{*}$ & 49.57 & 40.87$^{**}$\\
		\cmidrule(lr){1-7}
		3 & Important features & low & 3.18 & 3.18 & 49.49& 51.89\\
		&  & medium & 3.35 & 3.38 & 54.32 & 58.53$^{**}$\\
		&  & high & 3.92 & 3.89 & 55.94 & 63.48$^{***}$\\
		& What if? & low & 3.14 & 3.10 &50.56 &54.26\\
		&  & medium & 3.48 & 3.50 &54.00 &59.44$^{***}$\\
		&  & high & 3.97 & 3.92 &56.62 &63.35$^{***}$\\
		\bottomrule
	\end{tabularx} 
\end{table} 

The interface of experiment 1 displayed metrics without contextual figures or estimates, and XAI elements failed to bridge this gap. Subjective perceptions remained moderately low across all AI literacy levels, with negligible pre- to post-experiment changes, indicating minimal impact on perceived usefulness, trustworthiness, or transparency. However, objective understanding measured by correct-response rates improved significantly for all groups, despite unchanged subjective confidence. Higher AI literacy correlated with lower initial performance but marked post-intervention gains, suggesting foundational knowledge enhances learning. The inverse relationship between self-assessed AI literacy and objective performance may reflect overconfidence in high-literacy participants, while low-literacy individuals adopted a more cautious interpretative approach. 

Experiment 2 was set in a CV ranking system. The experiment tested all three XAI stimuli. Subjective perceptions improved post-intervention, particularly among medium- and high-literacy participants, who reported increased trust, transparency, and usefulness. Objective understanding, however, was inconsistent: lower-literacy groups often performed worse, suggesting XAI elements may have confused them, whereas medium- and high-literacy participants benefited most, particularly from \textsc{Important features} explanations. Abstract elements like \textsc{What if} and \textsc{Model criteria} yielded poorer results across all groups. As in Experiment 1, higher AI literacy again correlated with lower baseline objective understanding, though gains were more pronounced for \textsc{Important features} and in a significant decline for \textsc{Model criteria}. 

Experiment 3 featured a complex app dashboard. The results showed minimal shifts in subjective ratings across conditions and literacy levels, likely due to the already intricate baseline design, to which additional explanations did not add much insights. Objective understanding, however, changed significantly for medium and high AI literacy groups. People with low levels of AI literacy remained rather unaffected. Unlike Experiments 1 and 2, higher-literacy participants consistently outperformed others in both subjective and objective measures while XAI-induced changes remained non-significant for values of subjective perception. 

XAI elements produced mixed effects on subjective perceptions: Experiment 2 demonstrated significant increases in perceived usefulness and trustworthiness, particularly for medium- and high-literacy users, while Experiments 1 and 3 showed no substantial subjective impact. For objective understanding, \textsc{Important features} improved scores in Experiment 1, and high-literacy participants benefited in Experiment 2. Performance declines in some groups suggest potential user confusion, overconfidence, or misplaced trust. Overly complex or abstract interfaces (Experiments 2 and 3) may have exacerbated these issues, as additional explanations either failed to clarify or were misinterpreted.

\subsection{Mediation of AI Literacy by subjective perception on objective understanding.}
We examined AI literacy's influence on objective understanding, assessing whether subjective perception mediated this relationship. Regression-based mediation analyses used $\Delta$ scores ($post-pre$) to quantify relative changes in objective understanding, clarifying how AI literacy interacts with XAI elements. For Experiments 2 and 3, we further tested whether XAI element type moderated improvements in objective understanding. 

%\begin{align*}
%	\text{mediator model:} \quad & \text{subjective perception (post)} = \beta_{0} + \beta_{1} \cdot \text{AI literacy} + \epsilon \\
%	\text{outcome model:} \quad & \Delta \text{objective understanding} = \beta_{0} + \beta_{1} \cdot \text{AI literacy} + \beta_{2} \cdot \text{subjective perception (post)} + \epsilon
%\end{align*}

Diagnostics revealed non-normality in key variables and heteroscedasticity in some regressions. To ensure robust inference, mediation effects were estimated via nonparametric bootstrapping (1\,000 resamples, percentile confidence intervals), with HC3 heteroscedasticity-robust standard errors applied to path models. All effects are reported on standardized ($z$) scales. 

A moderated mediation model was analyzed per experiment to determine whether AI literacy’s effect on objective understanding was mediated by subjective perception. For Experiments 2 and 3, we additionally tested whether these pathways varied across experimental groups. Dummy variables distinguished the \textsc{Model criteria} and \textsc{Important factors} groups from the \textsc{What if} reference group. The first moderation model evaluated whether the mediation path differed by group, testing if the association between AI literacy and subjective perception varied across conditions. A second model assessed group-specific direct effects of AI literacy and subjective perception on outcomes. This approach explored whether indirect and direct effects depended on randomized group assignment (i.e., exposure to different XAI elements), providing nuanced insights into their differential impacts. ANOVA tests further evaluated the statistical significance of group differences in moderation effects. The effect strengths of each dashboard are reorted in Table~\ref{tab:effects}, the results of regression-based mediation analysis are summarized in Table~\ref{tab:regression}.

\begin{table}[!t]
	\centering \scriptsize
	\caption{Effect strength of mediation and outcome models. Notes: $a$-path (AI Literacy~$\rightarrow$~Subjective perception), $b$-path (Subjective perception~$\rightarrow$~Objective understanding), and $c'$-paths (AI Literacy~$\rightarrow$~Objective understanding). Significance: $^{*} p \leq .05$, $^{**} p \leq .01$, $^{***} p \leq .001$. All variables were standardized ($z$).}
	\label{tab:effects}
	\begin{tabularx}{\textwidth}{cccXXX}
		\toprule
		Exp.   &   Grp     &   n   &   $a$-path                          &   $b$-path                          &   $c'$-path                     \\
		\midrule
		1      &   IF      &   410 & $b=0.45, t=9.00, p < .001^{***}$ & $b=0.15, t=2.96, p=.003^{**}$  & $b=0.09, t=1.52, p=.128$     \\
		2      &   CF      &   138 & $b=0.49, t=5.23, p < .001^{***}$ & $b=0.19, t=2.55, p=.012^{*}$  & $b=0.12, t=1.52, p=.131$     \\
		2      &   MC      &   136 & $b=0.43, t=5.15, p < .001^{***}$ & $b=-0.01, t=-0.11, p=.914$   & $b=0.07, t=0.94, p=.350$     \\
		2      &   IF      &   136 & $b=0.41, t=5.75, p < .001^{***}$ & $b=0.45, t=4.40, p < .001^{***}$ & $b=0.24, t=2.97, p=.004^{**}$ \\
		3      &   CF      &   209 & $b=0.43, t=7.04, p < .001^{***}$ & $b=0.17, t=2.39, p=.018^{*}$  & $b=0.00, t=0.00, p=.998$     \\
		3      &   IF      &   201 & $b=0.42, t=6.25, p < .001^{***}$ & $b=0.21, t=2.90, p=.004^{**}$ & $b=0.08, t=0.92, p=.357$     \\
		\bottomrule
	\end{tabularx}
\end{table}

In Experiment 1, AI literacy positively predicted subjective perception ($b = 0.45$, $t = 9.00$, $p < .001$). In the outcome model, subjective perception was positively associated with objective understanding ($b = 0.15$, $t = 2.96$, $p = .003$), whereas the direct effect of AI literacy was not significant after accounting for subjective perception ($b = 0.09$, $t = 1.52$, $p = .128$). The mediation analysis corroborated a clear indirect pathway: the $ACME$ was $0.067$ ($p < .001$). The $ADE$ was not statistically different from zero ($0.087$, $p = .120$), while the total effect was significant ($0.154$, $p = .004$). Approximately 44\,\% of the total effect was mediated ($prop. mediated = 0.436$, $p = .004$). Taken together, these findings indicate that higher AI literacy is associated with gains in objective understanding primarily because it improves subjective perceptions of the UI, which, in turn, fosters understanding. The absence of a robust direct pathway once M is included, combined with a sizable proportion mediated, supports a mechanism in which users’ subjective perception of the interface is a central conduit linking AI literacy to objective understanding in this experiment. 

In experiment 2, aggregating across all interfaces, both the indirect and direct pathways were robust: $ACME = 0.107$ ($p < .001$), $ADE = 0.136$ ($p = .004$), total effect $= 0.242$ ($p < .001$), with 44\,\% mediated ($p < .001$). The subgroup analyses revealed diverse results. In the \textsc{What if} explanation, the mediation was moderate and significant ($ACME = 0.089$, $p = .020$), with a significant total effect and a non-significant direct effect. The \textsc{Model criteria} XAI UI showed neither significant indirect nor direct paths, and the total effect was marginal. In contrast, the \textsc{Important feature} condition exhibited the largest effects: $ACME = 0.185$ ($p < .001$), $ADE = 0.241$ ($p = .006$), and a substantial total effect ($0.427$, $p < .001$); the proportion mediated was $0.434$ ($p < .001$). Moderation tests showed no evidence that the $a$-path ($X~\rightarrow~M$) varied by XAI element, but interactions in the outcome model were significant for both X and M, indicating that the b- and/or $c'$-paths were amplified in the \textsc{Important features} group and attenuated in \textsc{Model criteria} group relative to the \textsc{What if} group. Thus, the mechanism -- AI literacy improving objective understanding via subjective perception -- operates across various XAI elements but is strongest when the interface explanations consist of important features and weakest when it relies on overall model criteria.

The overall mediation of experiment 3 replicated the pattern observed in experiment 1, with a dominant indirect pathway and no robust direct path. $ACME$ was $0.080$ ($p < .001$), $ADE$ was not significant ($0.033$, $p = .546$). The total effect was positive and significant ($0.113$, $p = .036$), and the proportion mediated was substantial ($0.708$, $p = .036$). Subgroup analyses (\textsc{What if} vs. \textsc{Important features}) showed significant $ACME$ in both conditions (\textsc{What if}: $0.073$, $p = .016$; \textsc{Important features}: $0.089$, $p = .002$). The total effect was significant in \textsc{Important features} ($0.170$ $p = .018$) but not in \textsc{What if}. Formal moderation tests, however, did not detect significant interactions on the $a$-path or on the $b$-/$c'$-paths, suggesting that differences across both groups were not statistically distinguishable. Consistent with Experiments 1 and 2, the data point to a robust indirect mechanism whereby AI literacy enhances objective understanding via improved subjective perceptions of the UI; in Experiment 3 this mechanism generalizes across both XAI elements and appears stronger when \textsc{Important features} are used. 

\begin{table}[!t]
	\centering 
	\caption{Mediation of AI literacy effects on objective understanding via subjective perception. Notes: ACME = Average Causal Mediation Effect; ADE = Average Direct Effect; Prop. med. = proportion mediated. Brackets show 95\,\% bootstrap percentile CIs (1\,000 resamples). Significance: $^{*} p \leq .05$, $^{**} p \leq .01$, $^{***} p \leq .001$. “Moderation” summarizes omnibus interaction tests on the $a$-path ($X~\rightarrow~M$) and $b$/$c'$-paths (M and X predicting Y). All variables were standardized ($z$).}
	\label{tab:regression}
	\begin{tabularx}{\textwidth}{cccXXXXl}
		\toprule
		Exp. & Grp & n & ACME & ADE & Total & Prop. med. & Moderation  \\
		\midrule
1 & All & 410 & 0.067 [0.022, 0.117]*** & 0.087 [-0.023, 0.196]  & 0.154 [0.052, 0.250]** & 0.436 [0.123, 1.320]** & n.a. \\
2 & All & 410 & 0.107 [0.061, 0.152]*** & 0.136 [0.043, 0.233]** & 0.242 [0.154, 0.334]*** & 0.440 [0.246, 0.740]*** & a: no; $b$/$c'$: yes \\
2 & CF  & 138 & 0.089 [0.019, 0.168]*   & 0.125 [-0.028, 0.287] & 0.214 [0.067, 0.375]** & 0.417 [0.072, 1.353]* & — \\
2 & MC  & 136 & -0.004 [-0.073, 0.073]  & 0.070 [-0.073, 0.213]  & 0.067 [-0.076, 0.202]  & -0.054 [-3.168, 3.230]  & — \\
2 & IF  & 136 & 0.185 [0.088, 0.281]*** & 0.241 [0.087, 0.404]** & 0.427 [0.273, 0.578]*** & 0.434 [0.209, 0.717]*** & — \\
3 & All & 410 & 0.080 [0.034, 0.129]*** & 0.033 [-0.075, 0.146]  & 0.113 [0.007, 0.213]* & 0.708 [0.154, 3.203]* & a: no; $b$/$c'$: no \\
3 & CF  & 209 & 0.073 [0.011, 0.141]*  & -0.0002 [-0.146, 0.162] & 0.072 [-0.071, 0.235] & 1.003 [-4.955, 13.895] & — \\
3 & IF  & 201 & 0.089 [0.028, 0.167]** & 0.081 [-0.085, 0.243]  & 0.170 [0.028, 0.324]* & 0.526 [0.112, 3.076]* & — \\

		\bottomrule
	\end{tabularx}
\end{table} 

\section{Discussion}
\label{sec:discussion}
Our experiment was designed to address two primary research questions: whether AI literacy influences HR managers’ subjective perceptions of XAI elements as well as their objective understanding (RQ1) and whether subjective perception mediates AI literacy towards objective understanding (RQ2). The results present a nuanced landscape, suggesting that AI literacy plays a significant but complex role in shaping both perceptions and comprehension of AI-driven dashboards.

\subsection{AI Literacy’s Influence on Perceptions and Understanding (RQ1)}

Higher AI literacy consistently correlated with more favorable subjective perceptions of AI dashboards across three experiments, aligning with prior XAI research emphasizing user literacy’s role in shaping attitudes toward AI tools \parencite{Miller.2019, Jansen.2024}. However, explanations significantly improved subjective perception only in Experiment 2 -- specifically for the most abstract dashboard -- and only among medium- and high-literacy users. In Experiments 1 and 3, adding XAI elements did not alter subjective perception, suggesting explanations are most effective when AI outputs are counterintuitive or lack contextualization.

Objective understanding revealed a nuanced interaction with AI literacy. High-literacy participants underperformed initially, particularly in Experiments 1 and 2, yet gained the most from XAI elements, though their performance remained below that of other groups. Feature-importance visualizations universally improved performance, whereas counterfactual and model-criteria explanations often reduced understanding among low- and medium-literacy users. This underscores the need to tailor explanations to users’ cognitive capacities, as complex explanations may hinder comprehension and erode trust \parencite{Ford.2023, Ehsan.2024}. The disparity between high subjective confidence and low objective performance suggests risks of \enquote{user confusion} or an \enquote{illusion of explanatory depth} \parencite{Chromik.2021, Wulff.2024}.

Feature-importance panels boosted correct-response rates across literacy levels in Experiment 1 and among high-literacy users in Experiment 2, validating their utility. Conversely, Experiment 3 showed XAI additions correlated with performance declines (though not statistically significant), indicating information-rich dashboards may overwhelm users when supplemented with further explanations.

\subsection{Subjective Perception as a Mediator for AI Literacy (RQ2)}

Mediation analyses revealed that 40–70\,\% of AI literacy’s effect on objective understanding was mediated by subjective perception, depending on the experiment and XAI type. Higher AI literacy enhanced understanding by fostering trust in dashboard trustworthiness and informativeness. Paradoxically, explanations did not significantly improve subjective perceptions, and high-literacy participants began with the lowest baseline understanding in Experiments 1 and 2 yet benefited most from explanations. This pattern suggests potential overconfidence, where literate users may over-rely on flawed mental models, leading to errors \parencite{Fernandes.2024, Ehsan.2024}. Further investigation such as response-time or eye-tracking data could clarify whether users rush judgments based on initial perceptions \parencite{VonZahn.2025}.

Ethically, these findings highlight risks of AI dashboards fostering misplaced confidence, which may perpetuate inequalities and harm \parencite{Chromik.2021a, Wang.2021}. Low-literacy users gain less from XAI, while high-literacy users may overestimate their comprehension. Responsible Human-AI interaction design must prioritize accessibility and adaptability to diverse literacy levels \parencite{Ehsan.2024, He.2023a}. The EU AI Act classifies HR applications (e.g., candidate screening) as high risk, mandating both robust explanations and user comprehension \parencite{EuropeanCommission.2021}. Our data suggest that XAI alone is insufficient; without parallel AI-literacy training, explanatory elements may exacerbate rather than mitigate algorithmic harm. A socio-technical approach integrating technical rigor with literacy programs is essential for ethical AI deployment in HR.

\subsection{Implications and Recommendations}
The societal and economic impacts of AI adoption in HR are significant. By improving AI literacy and designing adaptive XAI systems, organizations can ensure responsible and ethical AI use, fostering fairness and transparency in decision-making. The findings have key implications for deploying AI dashboards in HR. Organizations should avoid using generic explanations on dashboards and instead implement layered, audience-adaptive XAI systems. These should provide concise cues with drill-down options for advanced users, allowing access to explanations suitable for all literacy levels and maximizing system effectiveness.

Implementing these systems should be combined with literacy training, as even modest improvements in literacy increase comprehension. Training should enhance HR professionals’ understanding of AI concepts and their ability to interpret AI-driven insights, while also addressing user overconfidence rooted in inflated self-assessments of technical skills. Regulatory measures, such as the AI Act, require mandatory AI training, cautious implementation, and continuous audits in high-risk areas like HR \parencite{Fernsel.2025, EuropeanCommission.2021}. However, mere formal compliance is not enough; HR managers must genuinely understand explanations to use them effectively, emphasizing the need for regulations ensuring explanations are accessible for all literacy levels.

Some limitations should be noted. Self-reported literacy may be biased, so future research should use objective literacy measures \parencite{Weber.2023a}. Employing static dashboard mock-ups may not capture the dynamics of interactive systems, which could change user strategies. Recent research highlights the potential of interactive or conversational explanations, such as those using LLMs, to explain model behavior to non-technical users \parencite{Mindlin.2025,Hernandez-Bocanegra.2023,Bertrand.2023}. Real-world AI dashboard interactions are more varied and complex, potentially affecting user perceptions and comprehension. The study’s focus on a German HR sample also limits generalizability, as cultural differences in attitudes towards AI may influence user interactions. The German context is unique due to institutionalized co-determination, where new technologies affecting work and employee rights make employee consent mandatory \parencite{Krzywdzinski.2023, Haipeter.2024}. Some German industries may also be structurally incompatible with AI tools like HR Analytics, which can conflict with local corporate cultures \parencite{Kalff.2020}. Replicating the study in other cultural settings will help assess the robustness and generalizability of these findings.

Future research should include longitudinal field trials to study how literacy training and adaptive XAI systems develop over time. Mixed-methods approaches can explore the overconfidence dynamic by combining quantitative and qualitative data, while interviews or focus groups could illuminate users’ decision-making processes when interacting with AI dashboards. Such qualitative data will provide deeper insights into cognitive and emotional factors shaping user interactions. Cross-cultural replications will further broaden the applicability of these results, informing global HR technology deployment and advancing understanding of the interplay between AI literacy, explanations, and different cultural contexts.

\section{Conclusion}
\label{sec:conclusion}
In conclusion, this study demonstrates that AI literacy is a pivotal but not sufficient condition for the responsible use of XAI in HRM. While higher AI literacy correlates with more positive perceptions of AI dashboards and, through that channel, supports increases in objective understanding, our findings also reveal that poorly matched explanation types can nullify or even reverse these benefits, particularly for users with lower literacy levels. Further, in two of three experiments, higher AI literacy was associated with overall lower performance in objective understanding. Consequently, organizations should pursue a dual strategy for responsible AI decision-making: raising the baseline of AI literacy among HR professionals while simultaneously designing explanation interfaces that are flexible and adaptable to varying levels of user literacy.

Such systems should be capable of providing layered explanations, starting with concise and easily digestible information for novices, while offering more detailed and complex explanations for expert users. This approach ensures that users at all literacy levels can access explanations that are appropriate for their level of understanding, thereby maximizing the effectiveness of the AI system and mitigating ethical risks or misaligned decisions. Designing adaptive XAI systems must accurately assess users' literacy levels and provide tailored explanations. This requires sophisticated algorithms and user profiling techniques, along with an understanding of effective explanations for different user groups. Organizations must ensure seamless integration into HR workflows and user-friendly design. 

Our study provides valuable insights into AI literacy's role in shaping perceptions of XAI in HRM, highlighting the complexity and need for further investigation. Pursuing the outlined research agenda can help develop effective, accessible, and understandable AI systems for all users. This ensures responsible and ethical AI use in HRM, benefiting organizations and individuals in their decision-making. 

\section*{Acknowledgments}
This research has been funded by the Hans-Böckler-Foundation Düsseldorf, Germany. Grant number: 2022-797-2.
\printbibliography

\end{document}